\documentclass[letterpaper]{article}

\usepackage[T1]{fontenc}

\usepackage{geometry}
\usepackage{setspace}
\usepackage[style = chem-acs, maxbibnames=99, maxcitenames=99]{biblatex}   
\usepackage{graphicx}
\usepackage{float}
\newfloat{scheme}{htbp}{los}
\floatname{scheme}{Scheme}
\floatname{chart}{Chart}
\newfloat{graph}{htbp}{loh}

\usepackage{chemformula} 

\usepackage[version = 4]{mhchem} 

\usepackage{authblk}
\author[1,2,3,*]{Scott Bailey}
\author[2,3]{Lothar Ratschbacher}
\author[2,3]{Hannes Griesser}
\author[2,4]{Sarah Scholten}
\author[2,4]{Andre Luiten}
\author[2,3]{Andy Boes}
\affil[1]{Defence Science and Technology Group, Edinburgh, SA 5111, Australia}
\affil[2]{Institute for Photonics, Advanced Sensing and Quantum Technologies (IPAS-QT), Adelaide University, Adelaide, SA 5005, Australia}
\affil[3]{School of Electrical and Mechanical Engineering, Adelaide University, Adelaide, SA 5005, Australia}
\affil[4]{School of Physics, Chemistry and Earth Sciences, Adelaide University, Adelaide, SA 5005, Australia}

\title{On-chip frequency-modulated laser with suppressed residual amplitude modulation}
\date{$^*$Email: scott.bailey@adelaide.edu.au}
\begin{document}

\maketitle

\begin{abstract} 
  Photonic integrated laser sources offer a compact, scalable platform for precision metrology and quantum sensing. In many cases this requires stabilising their emission to frequency references via sideband modulation techniques such as Pound--Drever--Hall and frequency modulation spectroscopy. Here, we present a fully integrated modulation scheme that synthesises stable sidebands via injection current modulation of semiconductor gain material whilst suppressing residual amplitude modulation (RAM). Utilising an integrated master-oscillator power-amplifier laser, this approach exploits amplitude and frequency modulation responses of the laser and amplifier that are asymmetric in phase and/or magnitude to dynamically cancel RAM. Applying this technique to a \ce{GaAs}-on-\ce{SiN} platform, we actively suppress intrinsic RAM by 39~dB at 10~MHz, achieving a RAM index of 10~ppm and a fractional RAM instability of $2.4 \times 10^{-7}$. This active, chip-scale RAM reduction scheme meets the stringent RAM instability requirements for high precision sideband locking. 
\end{abstract}

\section*{Keywords}

Heterogeneously integrated photonic chip laser, Photonic integrated circuits, Residual amplitude modulation, Complex modulation

\section{Introduction}
\label{sec:intro}
Photonic integrated circuits (PICs) have emerged as a platform for the advancement and deployment of photonic systems with a lower size, weight, power and cost footprint. For example, PIC laser sources have proven to achieve the frequency noise performance \cite{isichenkoSubHzFundamentalSubkHz2024} at the wavelengths of interest required for applications such as chip-scale quantum sensors \cite{Newman:19,Hummon:18,Morrow2026}, trapped-ion control \cite{Niffenegger:20,Mehta2020} and neutral atom manipulation \cite{Nejadriahi:24,ropp2023integrating}. Highly coherent, narrow-linewidth lasers are fundamental for driving precise atomic transitions, performing high-fidelity qubit operations, and maintaining long optical coherence times. The development of these integrated narrow-linewidth lasers has accelerated through the heterogeneous integration of III-V gain materials with ultra-low-loss waveguides, such as silicon nitride (SiN) \cite{Bauters:11,Xiang:22}. This enables the formation of extended cavity diode lasers (ECDLs) on-chip, producing highly coherent tunable lasers within the visible and near-infrared spectra \cite{tranTutorialNarrowLinewidth2019, Tran2022, Zhang23,castroIntegratedModeHopFreeTunable2024}. 

To reach the performance required for precision measurement applications \cite{Fortier2026}, their optical frequencies need to be stabilised to ultra-narrow optical cavities or atomic references using high-bandwidth interrogation techniques such as Pound--Drever--Hall (PDH) locking or frequency modulation spectroscopy. These stabilisation techniques rely on frequency or phase modulation (FM or PM) to generate RF sidebands for locking to high-Q optical reference cavities \cite{isichenkoMultilaserStabilizationAtomicdisciplined2026} or atomic resonances \cite{Bjorklund:80}. 

Residual amplitude modulation (RAM) generated during optical modulation introduces offsets and potential drifts into the demodulated error signal, compromising both the frequency accuracy and long-term stability of the lock. Traditionally, active minimisation of RAM in bulk electro-optic modulators relies on stabilising temperature and field induced crystal birefringence drifts using active DC-bias and thermal servos \cite{Wong:85, Zhang:14,Gillot:22,Parke:25,zhaoMeasurementSuppressionResidual2026a}. Alternatively, a scheme called complex modulation can cancel RAM in the optical domain by driving an extra-cavity electro-optic amplitude modulator or acousto-optic modulator with an RF cancellation tone matched in amplitude and phase with the detected RAM \cite{chia2022complex,Nguyen2024,Kedar:24,Ahern2025,andeweg2026active}. 

Using external modulators and servos for the modulation of lasers and suppression of RAM based on PIC platforms would offset the size, weight, power and cost advantages of these integrated chip solutions. Hence, the pursuit of a fully integrated efficient narrow-linewidth laser with RF sideband generation on chip for frequency stabilisation and active RAM suppression is desirable. To achieve this, the integration of active materials for FM or PM, such as thin-film lithium niobate \cite{rabieiHeterogeneousLithiumNiobate2013} or III-V compound semiconductors, is required \cite{komljenovicHeterogeneousSiliconPhotonic2016a,montifioreBlueNearIRIntegrated2026b}, which increases chip complexity. A different route to synthesising FM with suppressed RAM has been performed within multi-electrode distributed feedback lasers using injection current modulation \cite{Yoshikuni1987MultielectrodeDF}; however, modulating within a single coupled cavity structure often couples carrier density variations to output power and linewidth degradation. 

In this contribution, we experimentally demonstrate a fully integrated narrow linewidth laser that synthesises FM for sideband generation with suppressed RAM. To achieve this, we utilise a tunable GaAs-on-SiN master-oscillator power-amplifier (MOPA) laser architecture, seen in Fig.~\ref{fig:Concept}a, which consists of an ECDL and an integrated semiconductor optical amplifier (SOA). The FM is achieved by modulating the current to the ECDL gain section. Building upon complex modulation, our approach detects the RAM generated in the ECDL and synthesises an RF signal driving the injection current of the SOA that suppresses the RAM in phase and amplitude. The feedback control actively suppresses RAM by 39~dB and achieving a RAM index of 10~ppm. The RAM instability was measured down to $2.4 \times 10^{-7}$ and maintained first-order RF sidebands with a modulation index around $\beta \approx 1$ for a 10~MHz modulation frequency.

\section{Concept}
\label{sec:Concept}
The fundamental challenge in generating pure FM or PM via direct current injection in semiconductor lasers is the intrinsic coupling between the real and imaginary components of the refractive index. Modulating the carrier density to induce a real refractive index shift (yielding PM) simultaneously induces an imaginary refractive index shift yielding amplitude modulation (AM). This relationship in semiconductor lasers, described by the linewidth enhancement factor $\alpha$ \cite{henryTheoryLinewidthSemiconductor1982,chuangLinewidthEnhancementFactor2014}, dictates that FM is always accompanied by RAM. This RAM leads to frequency errors in most locking schemes, and fluctuations in RAM cause instability in the final frequency output \cite{Shi2018}. 

\begin{figure}[ht!]
\centering
\includegraphics[width=0.7\linewidth]{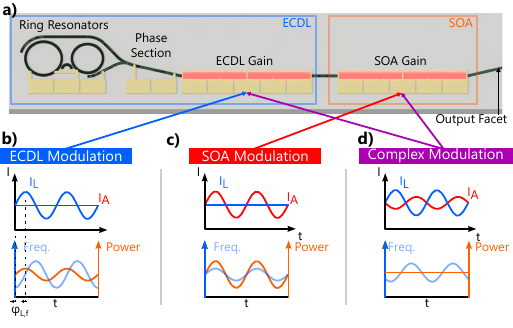}
\caption{Concept of an integrated extended cavity laser with residual amplitude modulation (RAM) suppression. \textbf{a)} Illustration of the GaAs-on-SiN master-oscillator power-amplifier (MOPA) laser platform, where active complex modulation is performed on the injection current of the extended cavity diode laser (ECDL) and semiconductor optical amplifier (SOA) gain sections. \textbf{b)} By modulating the injection current $I_{\text{L}}$ into the ECDL section and keeping the SOA current $I_{\text{A}}$ static, frequency modulation (FM) alongside the parasitic amplitude modulation (AM) with potentially different phase delays are produced in the resultant optical field. \textbf{c)} By modulating the injection current $I_{\text{A}}$ into the SOA whilst keeping $I_{\text{L}}$ static, a weak FM and strong AM are produced. \textbf{d)} When modulating both $I_{\text{L}}$ and $I_{\text{A}}$ at a specific amplitude ratio and phase difference, the AM vectors are able to cancel each other out whilst maintaining the FM component in the resultant optical field.}
\label{fig:Concept}
\end{figure}

To suppress RAM without sacrificing the desired FM, we adapt a technique known as complex modulation \cite{chia2022complex,Nguyen2024}, traditionally utilised in bulk electro-optic modulator assemblies. In this context, complex modulation detects RAM through lock-in amplification and uses its measured in-phase ($I$) and quadrature ($Q$) components to generate a new RF signal that actuates on an intensity modulator, actively suppressing the RAM. 

Implementing this on a PIC requires two independent active sections that exhibit different AM and FM transfer functions in phase and/or amplitude. In the MOPA laser architecture (Fig.~\ref{fig:Concept}a), this transfer function difference is provided by the distinct physical roles of the laser gain and the SOA sections. In the ECDL, modulation of the injection current produces a real and imaginary refractive index change that perturbs the cavity resonance frequency, leading to strong FM alongside some RAM (Fig.~\ref{fig:Concept}b). At higher modulation frequencies, phase shifts between the ECDL AM and FM responses can occur and are attributed to the different sensitivities to thermal contributions. Conversely, the SOA resides outside the ECDL, and varying its injection current influences the output field predominantly through linear, single-pass power amplification, accompanied by a comparatively weak phase modulation intrinsic to the SOA's own carrier-induced index change (Fig.~\ref{fig:Concept}c). RAM can be suppressed by driving the ECDL to generate the primary FM sidebands and synchronously driving the SOA with a precisely scaled, phase-shifted control signal. The system destructively interferes the combined AM contributions while preserving the FM sidebands, synthesising a pure frequency-modulated optical field (Fig.~\ref{fig:Concept}d).

Beyond the standard coupling of the ECDL seed power affecting the total SOA output power, additional coupling is present from non-ideal optical isolation between the two components. As a consequence, a fraction of the SOA output re-enters the ECDL, perturbing its resonance. 

Our RAM suppression scheme detects and suppresses amplitude modulation at the modulation frequency $\Omega$ via lock-in demodulation and is thus insensitive to the source of RAM on the coherent optical carrier. Successful suppression of the RAM therefore does not require perfect decoupling of the ECDL and SOA, but only sufficient asymmetry in their net AM and FM transfer functions.

\section{Theory}
\label{sec:Methods}
To model the RAM generated by the MOPA system, we represent the time-dependent injection currents into the ECDL and SOA gain sections as sinusoidal modulations of amplitude $I_{\text{AC}}$ superimposed on their respective DC bias currents $I_{\text{DC}}$ at the modulation frequency $\Omega$:

\begin{align}
   I_{\text{\tiny{L}}}(t) &= I_{\text{\tiny{L,DC}}} + I_{\text{\tiny{L,AC}}} \sin(\Omega t + \phi_{\text{\tiny{L}}}), \label{eq:injection_current_L} \\
   I_{\text{\tiny{A}}}(t) &= I_{\text{\tiny{A,DC}}} + I_{\text{\tiny{A,AC}}} \sin(\Omega t + \phi_{\text{\tiny{A}}}). \label{eq:injection_current_A}
\end{align}

By operating both gain sections above threshold but below saturation, and restricting the modulation to small signals at frequencies significantly lower than the carrier recombination rates ($\Omega \ll 1/\tau_c$), we adopt a phenomenological, linearised model to describe the power response and its components. Within this quasi-static regime, the output power of each section is proportional to its injection current, allowing us to formulate the total RAM contribution based on the superposition of these two gain responses \cite[p.~70]{ColdrenDiodeLasersandPhotonics}:

\begin{align}
P_{\text{\tiny{L}}}(I_{\text{\tiny{L}}}(t)) &= P_{\text{\tiny{L,DC}}} + \eta_{\text{\tiny{L}}} I_{\text{\tiny{L,AC}}} \sin(\Omega t + \phi_{\text{\tiny{L,P}}}(\phi_{\text{\tiny{L}}},\Omega)), \label{eq:power_response_L} \\
G_{\text{\tiny{A}}}(I_{\text{\tiny{A}}}(t)) &= G_{\text{\tiny{A,DC}}} + \gamma_{\text{\tiny{A}}} I_{\text{\tiny{A,AC}}} \sin(\Omega t + \phi_{\text{\tiny{A,P}}}(\phi_{\text{\tiny{A}}},\Omega)), \label{eq:gain_response_A}
\end{align}
where $\eta_{\text{\tiny{L}}}(\Omega) = \left. \frac{\partial P_{\text{\tiny{L}}}}{\partial I_{\text{\tiny{L}}}} \right|_{I_{\text{\tiny{L,DC}}}}$ represents the laser slope efficiency (units: W/A) and $\gamma_{\text{\tiny{A}}}(\Omega) = \left. \frac{\partial G_{\text{\tiny{A}}}}{\partial I_{\text{\tiny{A}}}} \right|_{I_{\text{\tiny{A,DC}}}}$ is the differential optical gain slope of the SOA (units: $\text{A}^{-1}$). For efficiency in subsequent derivations, we define the modulation amplitudes as $P_{\text{\tiny{L,AC}}} = \eta_{\text{\tiny{L}}} I_{\text{\tiny{L,AC}}}$ and $G_{\text{\tiny{A,AC}}} = \gamma_{\text{\tiny{A}}} I_{\text{\tiny{A,AC}}}$.

For clarity, we define the relative modulation phase as $\Delta\phi_P = \phi_{\text{\tiny{A,P}}} - \phi_{\text{\tiny{L,P}}}$ and drop the explicit $\Omega$ dependence in the notation. Without loss of generality, we set the ECDL modulation phase as the reference, $\phi_{\text{\tiny{L,P}}} = 0$.

The power from the MOPA laser can be described phenomenologically as: 
\begin{equation}
\label{eq:linearmodel}
    \begin{split}
        P_{\text{\tiny{MOPA}}}(t) &= P_{\text{\tiny{L}}}(I_{\text{\tiny{L}}}(t)) \cdot G_{\text{A}}(I_{\text{\tiny{A}}}(t)) \\ 
        &= \big[ P_{\text{\tiny{L,DC}}} + P_{\text{\tiny{L,AC}}} \sin(\Omega t) \big] 
        \cdot \big[ G_{\text{\tiny{A,DC}}} + G_{\text{\tiny{A,AC}}} \sin(\Omega t + \Delta\phi_{\text{\tiny{P}}}) \big] \\
        &= P_{\text{\tiny{L,DC}}} G_{\text{\tiny{A,DC}}} 
        + \frac{1}{2}P_{\text{\tiny{L,AC}}} G_{\text{\tiny{A,AC}}} \cos(\Delta\phi_{\text{\tiny{P}}}) + P_{\text{\tiny{L,AC}}} G_{\text{\tiny{A,DC}}} \sin(\Omega t) \\
        &\quad + P_{\text{\tiny{L,DC}}} G_{\text{\tiny{A,AC}}} \sin(\Omega t + \Delta\phi_{\text{\tiny{P}}}) - \frac{1}{2}P_{\text{\tiny{L,AC}}} G_{\text{\tiny{A,AC}}} \cos(2\Omega t + \Delta\phi_{\text{\tiny{P}}}).
    \end{split}
\end{equation}
The third and fourth terms in Eq.~\ref{eq:linearmodel} represent the time-varying RAM occurring at the driving frequency of the modulation signals. Note that the $2\Omega$ component, arising from the non-linear nature of the MOPA transfer function, falls outside the detection bandwidth of the RAM control loop. The first-order RAM contribution to the power spectrum that will be detected and controlled can thus be described as:
\begin{equation}
\label{eq:ram_components}
    \begin{split}
    P_{\text{\tiny{RAM}}}(t) &= P_{\text{\tiny{L,AC}}} G_{\text{\tiny{A,DC}}} \sin(\Omega t) + P_{\text{\tiny{L,DC}}} G_{\text{\tiny{A,AC}}} \sin(\Omega t + \Delta\phi_{\text{\tiny{P}}}) \\
    &= \big[ P_{\text{\tiny{L,DC}}} G_{\text{\tiny{A,AC}}} \sin(\Delta\phi_{\text{\tiny{P}}}) \big] \cos(\Omega t) + \big[ P_{\text{\tiny{L,AC}}} G_{\text{\tiny{A,DC}}} + P_{\text{\tiny{L,DC}}} G_{\text{\tiny{A,AC}}} \cos(\Delta\phi_{\text{\tiny{P}}}) \big] \sin(\Omega t)\\
    &\equiv I_{\text{\tiny{RAM}}} \cos(\Omega t) + Q_{\text{\tiny{RAM}}} \sin(\Omega t).
    \end{split}
\end{equation}
Demodulation of $P_{\text{RAM}}$ at $\Omega$ is then performed via lock-in detection, extracting the error signals $I_{\text{RAM}}$ and $Q_{\text{RAM}}$. We use these $I_{\text{RAM}}$ and $Q_{\text{RAM}}$ error signals, adjustable digital gains and a new set of orthogonal sine and cosine waveforms to create a new summed RF signal $R_{\text{supp}}$ via complex modulation: 
\begin{equation}
\label{eq:R_supp}
R_{\text{\tiny{supp}}}(t) = -P_{\text{\tiny{I}}} \cdot I_{\text{\tiny{RAM}}}\cos(\Omega t+\phi_{\text{\tiny{off}}}) - P_{\text{\tiny{Q}}} \cdot Q_{\text{\tiny{RAM}}}\sin(\Omega t+\phi_{\text{\tiny{off}}}).
\end{equation}

The synthesised RF signal $R_{\text{supp}}(t)$ is combined with the DC bias current supplied by the current driver and applied to the SOA injection current. As $R_{\text{supp}}(t)$ is synthesised from $I_{\text{RAM}}$ and $Q_{\text{RAM}}$, this forms a proportional negative-feedback loop where deviations of $I_{\text{RAM}}$ and $Q_{\text{RAM}}$ will drive $R_{\text{supp}}(t)$ to suppress it. For the $I$ and $Q$ feedback paths to act independently, such that a correction derived from $I_{\text{RAM}}$ does not influence $Q_{\text{RAM}}$, and vice versa, the phase reference used to generate the $\sin(\Omega t)$ and $\cos(\Omega t)$ components of $R_{\text{supp}}(t)$ is aligned with the static phase delay between the SOA actuator and the lock-in detector. In practice this is set by a single calibrated phase offset, $\phi_{\text{\tiny{off}}}$, in a field programmable gate array (FPGA) \cite{Nguyen2024}. 

\section{Experimental Setup}
\begin{figure*}[h!]
    \centering
    \includegraphics[width=\linewidth]{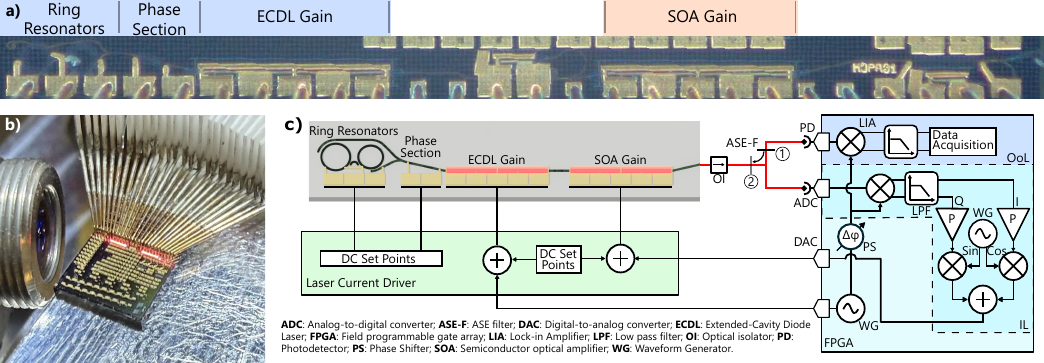}
    \caption{The experimental setup to perform injection current modulation into the ECDL and SOA gain sections to achieve frequency modulation with suppressed RAM. \textbf{(a)} Microscope picture of the GaAs-on-SiN MOPA laser platform. \textbf{(b)} Photograph of the PIC platform provided by Nexus Photonics, which contains several MOPA systems as seen in \textbf{(a)} with probes that provide current from a laser current driver. \textbf{(c)} Schematic of the overall control loop setup, including the chip scale laser, free-space optical detection, FPGA based controller and current drivers. The FPGA contains both in-loop (IL) and out-of-loop (OoL) pathways that provide feedback for complex modulation and independent measurement, respectively. An ASE-filter is present that can be switched to filter ASE from only the OoL (position 1) or both the OoL and IL (position 2).}
    \label{fig:ExpDesign}
\end{figure*}

The integrated laser (Nexus Photonics) used in this complex modulation scheme is shown in Fig.~\ref{fig:ExpDesign}, which comprises GaAs III-V semiconductor gain material wafer-bonded onto low-loss SiN waveguides. The ECDL consists of a GaAs gain section, a Vernier ring resonator structure composed of tunable SiN ring resonators and waveguide phase section. An additional GaAs gain section is outside of this ECDL and functions as the SOA \cite{tranTutorialNarrowLinewidth2019,Morrow2026}. 

The PIC laser is placed on a temperature controlled stage, seen in Fig.~\ref{fig:ExpDesign}b, where a laser current driver (Koheron DRV800) injects current into the separate PIC components. The Vernier ring resonators and phase section are driven with heater currents for thermo-optic frequency tuning. The ECDL and SOA gain sections are set to operating currents and dynamically modulated by an RF signal through the laser current driver's high-bandwidth modulation inputs.

The optical output power from the PIC output facet is collimated by a lens followed by a free-space optical isolator to minimise back-reflections. The optical field is split evenly between two fixed gain silicon photodetectors (Thorlabs PDA8A2), one for in-loop (IL) RAM detection and suppression and another for an out-of-loop (OoL) measurement pathway. 

Two experimental configurations are realised to investigate the effects of modulated broadband amplified spontaneous emission (ASE) on this complex modulation scheme. A narrow bandpass ASE filter (ASE-F), formed by appropriate tuning of two laser line filters (Thorlabs FBH785-3 and FBH780-3), is positioned to either filter ASE from the OoL PD (ASE-F position 1) or from both the OoL and IL PDs (ASE-F position 2) as seen in Fig.~\ref{fig:ExpDesign}c. The ASE-F is tuned to isolate RAM contributions on the carrier from the modulating background ASE, as the PD spectral bandwidths will otherwise integrate all fluctuating power components at $\Omega$.  

A single FPGA system (Moku:Pro) is utilised to implement both the IL RAM suppression and OoL measurement pathways: it synthesises the RF modulation signals applied to the ECDL and SOA injection currents, performs simultaneous lock-in detection of the RAM in both the IL and OoL PD pathways and executes complex modulation within the IL pathway. Both lock-in amplifiers demodulate the signals received by the IL and OoL PDs at the modulation frequency $\Omega$, driving the injection currents into the ECDL and SOA gain sections. In the IL and OoL pathways the demodulated signals are low-pass filtered at 0.7~Hz to remove higher frequency components while compensating for slow thermal and environmental drifts influencing RAM. The IL pathway processes the demodulated in-phase $I_{\text{\tiny{RAM}}}$ and quadrature $Q_{\text{\tiny{RAM}}}$ error components through proportional gain stages before synthesising the RAM suppression signal (Eq.~\ref{eq:R_supp}). This signal is digitally generated by scaling cosine and sine waveforms at $\Omega$ by the proportional $I_{\text{\tiny{RAM}}}$ and $Q_{\text{\tiny{RAM}}}$ values, respectively, and summing them into a single counter-phase modulation signal applied to the SOA that actively suppresses the amplitude of the RAM generated during ECDL modulation.

\section{Results and Discussion}
\label{sec:results}
\begin{figure*}[h!]
    \includegraphics[width=\textwidth]{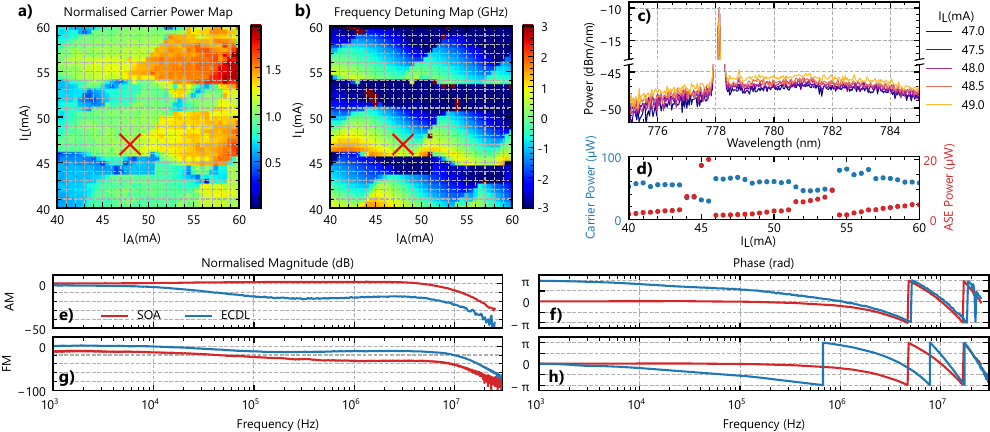}
    \caption{Static and dynamic tuning maps of the heterogeneously integrated \ce{GaAs}-on-\ce{SiN} MOPA. Normalised carrier power \textbf{(a)} and frequency detuning \textbf{(b)} from the PIC as a function of the ECDL ($I_{\text{L}}$) and SOA ($I_{\text{A}}$) DC injection currents. The red crosses denote the operating point ($I_\text{L}$, $I_\text{A}$) = (47~mA, 48~mA) for subsequent RAM suppression experiments. \textbf{(c)} The optical power spectrum sampling a fraction of the laser output at $I_{\text{A}}$ = 48.0~mA as $I_{\text{L}}$ is varied. \textbf{(d)} Measured power in the carrier and broadband ASE at $I_{\text{A}}$ = 48.0~mA as $I_{\text{L}}$ is swept. The current into the phase and ring resonator elements was not changed during the sweeps in \textbf{(c)} and \textbf{(d)}. \textbf{(e)} Normalised amplitude modulation (AM) magnitude (dB relative to SOA AM at 100~Hz)  and \textbf{(f)} phase response as ECDL and SOA currents were independently modulated. \textbf{(g)} Normalised frequency modulation (FM) magnitude (dB relative to the ECDL FM at 100~Hz) and \textbf{(h)} phase response as ECDL and SOA currents were independently modulated. Results are shown for the ASE-filtered case.}
    \label{fig:Results_1}
\end{figure*}

The integrated MOPA laser was characterised in detail. The free-space optical power and frequency were mapped in Fig.~\ref{fig:Results_1}a as a function of the DC injection currents applied to both the ECDL and SOA gain sections. Mode hops are present when varying both the ECDL and SOA currents, indicated by sharp changes in power and frequency. An operating point of ($I_\text{L}$, $I_\text{A}$) = (47~mA, 48~mA) near 778.08~nm (red cross in Fig.~\ref{fig:Results_1}a and Fig.~\ref{fig:Results_1}b) was selected for subsequent modulation experiments, motivated by the rubidium two-photon $5S_{1/2}\rightarrow 5D_{5/2}$ transition \cite{NEZ1993432} used in optical atomic clocks \cite{PhysRevApplied.9.014019,Beard:24,Morrow2026}.

Next, an optical spectrum analyser was used to measure the spectral power distribution around the carrier. Figure~\ref{fig:Results_1}c shows the optical power spectra of the unfiltered MOPA output as $I_{\text{L}}$ is varied and $I_{\text{A}}$ is kept at 48~mA, while Fig.~\ref{fig:Results_1}d presents the corresponding power contained in the carrier and ASE background. Even in between mode hops, their relative powers show different behaviour. Specifically, the carrier power steps down between regions of relatively constant power, whereas the ASE power has a tendency to ramp up.

This differing power behaviour between the carrier and background is likely driven by a combination of cavity mode detuning and potential amplifier saturation effects. As $I_{\text{L}}$ detunes the longitudinal lasing mode from the Vernier cavity resonance, an associated increase in threshold carrier density contributes to the rising ASE background \cite{ColdrenDiodeLasersandPhotonics}. 

Figures~\ref{fig:Results_1}e-h show the AM and FM transfer functions when $I_\text{L}$ and $I_\text{A}$ are modulated independently around ($I_\text{L}$, $I_\text{A}$) = (47~mA, 48~mA). At $\Omega$ = 10~MHz, current modulation of the ECDL gain section yields a stronger FM response coupled with undesired AM, while modulation of the SOA gain section predominantly generates AM with a comparatively weak FM contribution.  

The AM-FM responses for the SOA in Fig.~\ref{fig:Results_1}f and Fig.~\ref{fig:Results_1}h remain in phase for all modulation frequencies $\Omega$. This is not the case for the ECDL where a phase offset between the AM-FM responses accumulates at higher modulation frequencies. These effects are tentatively attributed to the different AM-FM sensitivities to bandwidth limited thermal contributions. Differences in the AM-FM phase and/or magnitude response is fundamentally required for the investigated complex modulation architecture.
\begin{figure*}[h!]
    \includegraphics[width=\linewidth]{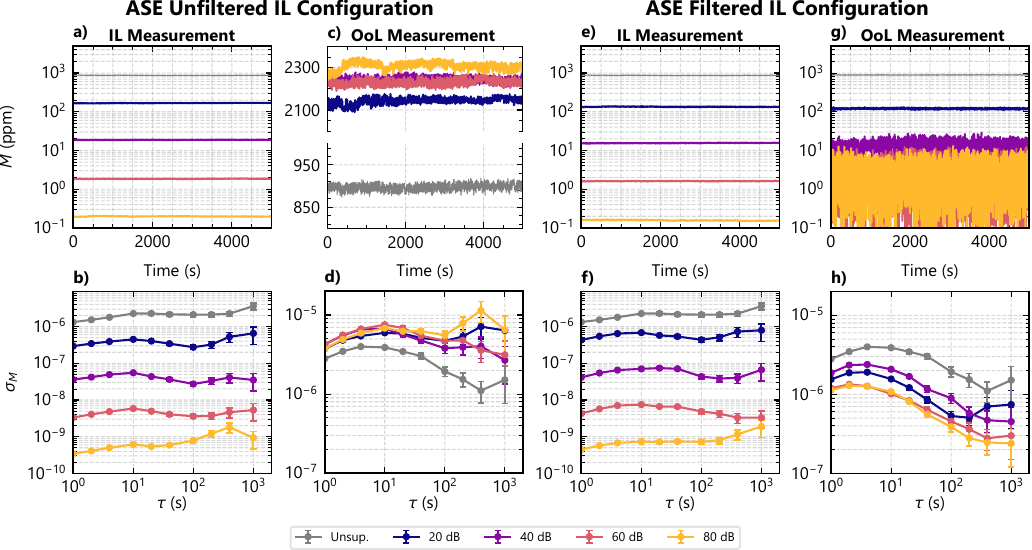}
    \caption{RAM modulation index and RAM suppression instability via complex modulation at 10~MHz. ASE unfiltered in-loop (IL) time-series RAM index and instability measurement on the \textbf{(a, b)} IL suppression and \textbf{(c, d)} out-of-loop (OoL) measurement pathways, corresponding to ASE-F position 1 in Fig.~\ref{fig:ExpDesign}c. ASE filtered IL time-series RAM index and instability measurement on the \textbf{(e, f)} IL suppression and \textbf{(g, h)} out-of-loop (OoL) measurement pathways, corresponding to ASE-F position 2 in Fig.~\ref{fig:ExpDesign}c. The coloured traces denote increasing proportional gains in the IL control loop (from 20~dB to 80~dB). The grey measurement across all plots represents the unsuppressed RAM modulation depth measurement and instability when ASE-F is in position 1.}
    \label{fig:10MHzPrePostLineFilter_M}
\end{figure*}
\subsection{Benchmarking of RAM}
To establish a baseline for the performance of the PIC laser and supporting control architecture, the system's unsuppressed RAM was first characterised in the IL and OoL pathways. Figure~\ref{fig:10MHzPrePostLineFilter_M} contains the time-series recording of the unsuppressed RAM index ($M = \sqrt{I_{RAM}^2+Q_{RAM}^2}/V_{\text{DC}}$) detected by the IL (Figs.~\ref{fig:10MHzPrePostLineFilter_M}a,e) and OoL pathways (Figs.~\ref{fig:10MHzPrePostLineFilter_M}c,g), denoted by grey curves in all the graphs. Modulating the ECDL injection current at 10~MHz produces an unsuppressed RAM baseline fluctuating around $M \approx $ 900~ppm as seen by the IL and OoL pathways when the ASE-F is in position 1 (see Fig.~\ref{fig:ExpDesign}c). 

The corresponding unsuppressed fractional amplitude instability, $\sigma_M$, of the IL (Figs.~\ref{fig:10MHzPrePostLineFilter_M}b,f) and OoL (Figs.~\ref{fig:10MHzPrePostLineFilter_M}d,h) RAM are also presented with instabilities varying between $\sigma_M \approx 1 \times 10^{-6}$ and $\approx 4 \times 10^{-6}$ without clear temporal trends.

\subsection{ASE Unfiltered In-Loop Scheme}

In precision spectroscopy and quantum sensing applications, the optical field interacts with spectrally selective features, meaning only the RAM on the carrier is relevant to the lock performance \cite{Shi2018,PhysRevA.92.063809}. However, because a standard photodetector is spectrally broadband, an unfiltered IL control pathway will integrate the carrier RAM and the broadband amplitude modulation produced by the ASE background at $\Omega$.

To evaluate how the complex modulation control loop responds to unfiltered ASE, the IL pathway was exposed to the full optical spectrum by placing the ASE-F in position 1 (see Fig.~\ref{fig:ExpDesign}c). Simultaneously, the OoL measurement pathway remained spectrally filtered to isolate and accurately monitor the true carrier RAM. With this configuration established, active RAM cancellation was implemented using proportional control loop gains ranging from 20~dB to 80~dB.

In the IL control pathway, increasing the proportional gain led to a reduction in both the measured RAM index (Fig.~\ref{fig:10MHzPrePostLineFilter_M}a) and instability (Fig.~\ref{fig:10MHzPrePostLineFilter_M}b). Conversely, in the ASE-filtered OoL detection pathway, the measured RAM index increased relative to the unsuppressed baseline to values between 2100~ppm and 2300~ppm (Fig.~\ref{fig:10MHzPrePostLineFilter_M}c). Furthermore, the OoL instability degraded above the unsuppressed regime across all tested gains, showing minimal dependence on loop gain (Fig.~\ref{fig:10MHzPrePostLineFilter_M}d). 

As the IL control pathway is unfiltered, the IL photodetector integrates both the carrier and background at $\Omega$ (Fig.~\ref{fig:Results_1}d). Consequently, the control loop attempts to suppress aggregated intensity modulation rather than the isolated carrier RAM. When the synthesized signal is applied to the SOA, it overcompensates the carrier to offset the ASE RAM. This artificially writes excess amplitude modulation back onto the carrier, manifesting as increased modulation depth (Fig.~\ref{fig:10MHzPrePostLineFilter_M}c) and increased instability (Fig.~\ref{fig:10MHzPrePostLineFilter_M}d) in the OoL measurements.

\subsection{ASE-filtered In-Loop Scheme}
To appropriately suppress carrier RAM as measured in the OoL pathway, the ASE-F was changed to position 2 to ensure the IL pathway would only integrate and suppress carrier RAM. The same RAM suppression via complex modulation, as performed in the unfiltered case, was implemented for the same proportional control loop gains. Similar to the unfiltered regime, the filtered IL pathway measured reductions in RAM index (Fig.~\ref{fig:10MHzPrePostLineFilter_M}e) and instability (Fig.~\ref{fig:10MHzPrePostLineFilter_M}f) with increasing gain. 

Crucially, the OoL pathway now measures a significant reduction in RAM index, suppressing RAM by 39~dB and achieving a suppressed RAM index of 10~ppm at 80~dB gain (Fig.~\ref{fig:10MHzPrePostLineFilter_M}g). This was accompanied by an overall reduction in fractional RAM instability below the unsuppressed regime across all integration times, reaching a minimum of $\sigma_M = 2.4 \times 10^{-7}$ at $\tau = $ 1000~s (Fig.~\ref{fig:10MHzPrePostLineFilter_M}h). 

This reduction in the OoL Allan deviation in Fig.~\ref{fig:10MHzPrePostLineFilter_M}h confirms that the primary source of instability dominating the unfiltered IL ASE state was the modulated broadband ASE background. By rejecting the modulated ASE noise prior to the IL detector, the control loop is no longer dominated by the modulated ASE, enabling it to accurately track and suppress the coherent carrier RAM. This increase in the OoL instability Fig.~\ref{fig:10MHzPrePostLineFilter_M}h indicates a transition from an ASE-limited regime to a regime defined by the technical noise differences in OoL and IL paths. 

\subsection{Frequency Modulation Index}
Next, the effect of RAM suppression on the frequency modulation index:
\begin{equation}
    \label{eq:beta}
    \beta(I_{\text{\tiny{AC}}},\Omega) = \frac{\Delta f(I_{\text{\tiny{AC}}})}{\Omega}
\end{equation}
was characterised. It describes the optical frequency deviation $\Delta f$ when modulating the injection current with depth $I_{\text{\tiny{AC}}}$ at $\Omega$. While operating the RAM suppressed complex modulation scheme, the laser carrier frequency was scanned across the resonance of a confocal optical cavity (linewidth $\kappa = 3.78~\text{MHz}$), by applying a current ramp to the phase section of the ECDL. $\beta$ was calculated by fitting Lorentzian functions to the carrier and first order sidebands~\cite{Supplee:94}. 
 
\begin{figure}[h!]
    \centering
    \includegraphics[width=0.7\linewidth]{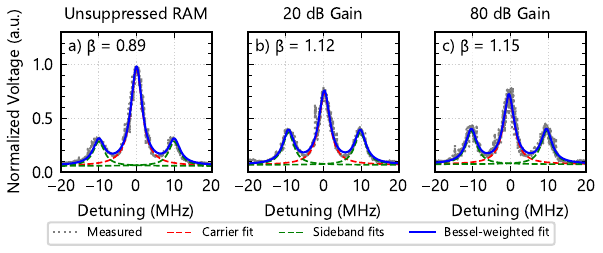}
    \caption{Normalised cavity transmission spectrum of the carrier and sidebands during \textbf{(a)} unsuppressed, \textbf{(b)} 20~dB and \textbf{(c)} 80~dB RAM suppression when the ASE-F was in position 2. Lorentzian functions have been fitted to the carrier and first order sidebands.}
    \label{fig:sidebands}
\end{figure}

Figure~\ref{fig:sidebands} shows the normalised transmission spectra for a 10~MHz modulation frequency. In the unsuppressed filtered state, the modulation index was calculated to $\beta = 0.89$ (Fig.~\ref{fig:sidebands}a). Engaging the complex modulation control loop led to an increase in the modulation index to $\beta = 1.12$ at 20~dB (Fig.~\ref{fig:sidebands}b) and $\beta = 1.15$ at 80~dB (Fig.~\ref{fig:sidebands}c) RAM suppression gain. 

The increase in frequency modulation index with higher proportional gains indicates that driving the SOA via complex modulation produces a coupled FM response alongside the desired RAM compensation. As previously observed in the frequency response analysis (Fig.~\ref{fig:Results_1}h), the SOA exhibits a $\sim \pi/2$ phase offset relative to the ECDL at $\Omega =$ 10~MHz. This FM accompanying the SOA RAM suppression superimposes with the intrinsic FM generated by the ECDL contributing to the net increase in total frequency modulation depth. The overall increase in frequency modulation depth enhances the sideband-to-carrier power ratio, successfully synthesising a pure FM optical field with symmetric RF sidebands suitable for high-finesse cavity locking.

\section{Outlook}
\label{sec:discussion}
To evaluate the impact of this integrated complex modulation scheme, we compare its performance for optical cavity stabilisation and atomic frequency references against state-of-the-art RAM suppression implementations. 

In cavity-based PDH frequency stabilisation, RAM instability induces a fluctuating DC offset in the demodulated error signal, shifting the laser frequency from resonance and adding frequency instability. The resulting upper bound on the RAM-induced fractional frequency instability, $\sigma_y(\tau)$, is governed by the discriminator slope \cite{Zhang:14}:

\begin{equation}
\sigma_y = \sigma_{RAM} \times \frac{\kappa}{\nu},
\label{eq:zhang_ram}
\end{equation}
where $\kappa$ represents the optical cavity linewidth, $\nu\approx$ 384.3~THz (778~nm) is the optical carrier frequency, and $\sigma_{\text{RAM}}(\tau)$ is the fractional RAM Allan deviation. If the investigated complex modulation scheme were used to perform a PDH lock to a high-finesse cavity with a 3 kHz cavity linewidth (e.g. ULE silicon cavity) \cite{Zhang:14}, our minimum measured RAM instability of $\sigma_{\text{RAM}} = 2.4 \times 10^{-7}$ at $\tau =$ 1000~s would project a RAM-limited fractional frequency instability floor of $\sigma_y \approx 1.87 \times 10^{-18}$. This RAM suppression instability, natively generated within the PIC and FPGA architecture, is comparable to traditional analog-stabilised bulk electro-optic modulators, which typically operate at a 1~ppm RAM index \cite{Zhang:14} and a RAM instability of $1.4 \times 10^{-7}$ \cite{Gillot:22}. This demonstrates that a fully integrated MOPA architecture can satisfy the RAM requirements of cavity-stabilised ultrastable lasers without the volume, insertion loss, or polarisation-alignment sensitivities of external bulk modulators.

Beyond optical cavities and PDH locking, intrinsic on-chip RAM suppression holds direct utility for compact atomic clocks and frequency standards based on rubidium vapor references, such as the two-photon $\text{5S}_{1/2} \rightarrow \text{5D}_{5/2}$ transition at 778~nm ($\kappa_{\text{atom}} \approx$ 330~kHz) \cite{NEZ1993432}. Such implementations typically operate at low modulation frequencies ($\Omega\approx$ 200~kHz), which reduces the required current modulation depth $I_{\text{\tiny{AC}}}$ to achieve the same $\beta$ (cf. Eq.~\ref{eq:beta}), hence reducing the intrinsic RAM produced. In atomic clock platforms, recent FPGA-based RAM suppression schemes utilising external bulk modulators have demonstrated residual RAM amplitudes of 10~ppm, supporting frequency instabilities in the $10^{-14}$ regime \cite{Nguyen2024}. 

While traditional implementations of complex modulation employ external broadband electro-optic amplitude modulators~\cite{Nguyen2024,chia2022complex}, which modulate carrier and ASE in a similar way, utilising an integrated SOA introduces a challenge due to the different modulation behaviour of the carrier and the ASE. Without filtering the modulated broadband ASE from the IL control pathway, the complex modulation loop integrates this incoherent modulating background power into the RAM suppression signal, leading to overcompensation and degraded suppression. In our implementation, this is mitigated by using an external bandpass filter with an effective width of 1~nm formed by two dielectric laser line filters. 

To progress towards a fully integrated heterogeneous architecture, future iterations can integrate the bandpass filter on-chip after the SOA output. This can be achieved by integrating silicon nitride Bragg gratings or high-$Q$ microring resonators, as demonstrated at 1550~nm to achieve sub-gigahertz passbands \cite{spencerLowKappaNarrow2015}.  

Furthermore, while complex modulation is an established concept, the specific implementation demonstrated here, utilising an optical amplifier to actively suppress the amplitude variations of a frequency-modulated oscillator, is fundamentally platform-agnostic. 
In a fully deployed frequency stabilisation system, the high-frequency RAM-free sidebands synthesised here can be paired with current feedback to the ECDL gain section, to achieve high-bandwidth suppression of laser frequency noise.

\section{Conclusion}
\label{sec:conclusion}
The implementation of active complex modulation within a GaAs-on-SiN integrated laser platform successfully overcomes the intrinsic phase-amplitude relationship during injection current modulation of an integrated laser. The system achieves a RAM suppression of 39~dB, a minimum RAM index of 10~ppm and a minimum fractional RAM instability of $\sigma_M = 2.4 \times 10^{-7}$ at an integration time of $\tau =$ 1000~s. This performance confirms that the modulation asymmetry between the ECDL and the SOA gain sections is sufficient to suppress the RAM whilst maintaining RF sideband strengths at modulation frequencies of 10~MHz appropriate for frequency stabilisation. 

Ultimately, this active, chip-scale RAM suppression scheme eliminates the reliance on external bulk modulators or further on-chip electro-optic material integration for frequency stabilisation. By meeting the instability requirements for techniques such as PDH or frequency modulation spectroscopy entirely on-chip, this architecture paves the way for deploying narrow-linewidth lasers in precision metrology, compact optical clocks, and portable quantum sensing systems with stringent size, weight and power requirements.

\section*{Acknowledgements}
The Commonwealth of Australia (represented by the Advanced Strategic Capabilities Accelerator) supports this research through a Defence Science Partnerships agreement. The authors thank Nexus Photonics for providing us with the integrated lasers. A.B. is supported by an ARC DECRA fellowship (DE230100964). S.K.S is the recipient of an ARC Australian Early Career Researcher Industry Fellowship (IE240100056).

\section*{Abbreviations}
\begin{tabular}{@{}ll@{}}
AC     & alternating current \\
ADC    & analog-to-digital converter \\
AM     & amplitude modulation \\
ASE    & amplified spontaneous emission \\
ASE-F  & amplified spontaneous emission filter \\
DAC    & digital-to-analog converter \\
DC     & direct current \\
ECDL   & extended cavity diode laser \\
FM     & frequency modulation \\
FPGA   & field programmable gate array \\
GaAs   & gallium arsenide \\
IL     & in-loop \\
LIA    & lock-in amplifier \\
LPF    & low-pass filter \\
MOPA   & master-oscillator power-amplifier \\
OI     & optical isolator \\
OoL    & out-of-loop \\
PD     & photodetector \\
PDH    & Pound--Drever--Hall \\
PIC    & photonic integrated circuit \\
PM     & phase modulation \\
PS     & phase shifter \\
RAM    & residual amplitude modulation \\
RF     & radio frequency \\
SiN    & silicon nitride \\
SOA    & semiconductor optical amplifier \\
WG     & waveform generator \\
\end{tabular}

\printbibliography

\end{document}